\documentclass[prl,twocolumn,altaffilletter,numerical,flushbottom,secnumarabic,superscriptaddress,floatfix]{revtex4-2}
\usepackage[utf8]{inputenc}
\usepackage[american]{babel}
\usepackage[T1]{fontenc}
\usepackage[pdftex]{graphicx}  
\usepackage{xcolor}
\usepackage{dcolumn}
\usepackage{comment}
\usepackage{bm}
\usepackage{dsfont}
\usepackage{amsthm}
\usepackage{mathrsfs}
\usepackage{bbold}
\usepackage{braket}
\usepackage{wrapfig}
\usepackage{mathtools}
\usepackage{float}
\usepackage{orcidlink}
\usepackage{physics}
\usepackage[normalem]{ulem}
\usepackage{etoolbox}

\usepackage{hyperref}
\hypersetup{colorlinks,bookmarksopen,bookmarksnumbered,citecolor=red,linkcolor=red,urlcolor=red}

\begin{document}

\title{Strong-to-Weak Spontaneous Symmetry Breaking in Monitored\\ Clifford Matchgate Circuits}

\author{Alessio Paviglianiti~\orcidlink{0000-0002-2719-7080}}
\affiliation{Institute of Physics, Ecole Polytechnique Fédérale de Lausanne (EPFL), CH-1015 Lausanne, Switzerland}
\affiliation{Center for Quantum Science and Engineering, Ecole Polytechnique Fédérale de Lausanne (EPFL), CH-1015 Lausanne, Switzerland}

\begin{abstract}
Monitored quantum circuits with dephasing generate mixed-state trajectories that can exhibit strong-to-weak spontaneous symmetry breaking (SWSSB). We characterize this mechanism in random Clifford matchgate circuits, which map exactly to a graphical description of clusters of Majorana operators that merge and split. We show that any finite dephasing rate turns the critical entangling phase of the pure monitored dynamics into a SWSSB phase of fermion parity, where Majoranas form a macroscopic cluster. At high measurement rates, the system enters a trivial phase characterized by small separate clusters, with a transition in the 2D percolation universality class. These results provide a minimal, exactly tractable description of SWSSB in circuits with unitary gates, measurements, and dephasing, and show the fragility of the underlying critical entangling phase.
\end{abstract}

\maketitle

In quantum many-body systems, the interplay between unitary evolution and measurements can give rise to special phases of matter with no counterpart in equilibrium physics. These phases are invisible to standard correlations of the trajectory-averaged state, and only become evident through information-theoretic probes that depend nonlinearly on the states of individual random realizations. The main example is provided by measurement-induced phase transitions (MIPTs) for entanglement, where a critical measurement rate separates an entangling phase from an area-law one~\cite{li2019,skinner2019,fisher2023,ippoliti2021,turkeshi2021,paviglianiti2023,sierant2022,fava2023}. This paradigm has since been extended to transitions in purification dynamics~\cite{gullans2020} and charge sharpening~\cite{agrawal2022,barratt2022}, as well as to other quantum resources such as non-stabilizerness~\cite{fux2024,bejan2024,paviglianiti2025} and non-Gaussianity~\cite{lumia2024}.

More recently, strong-to-weak spontaneous symmetry breaking (SWSSB)~\cite{lee2023,sala2024,ma2025,lessa2025,weinstein2025,wang2026} has emerged as a novel type of mixed-state phase. Open systems with a strong symmetry are described by mixtures of pure states that share a common symmetry sector, as opposed to weak symmetries, which are only conserved on average over the ensemble~\cite{buca2012}. In SWSSB, the strong symmetry spontaneously breaks down to its weak counterpart, in analogy with spontaneous symmetry breaking in closed systems. Like MIPTs, this phenomenon is invisible to conventional correlators, which remain short-ranged, and is instead signaled by long-range order in nonlinear correlators. The need for these probes makes SWSSB challenging to study, requiring either solvable field-theoretical approaches for replicated open dynamics~\cite{hauser2026,zerba2025} or large-scale numerical simulations of full density matrices. 

\begin{figure}[t!]
  \includegraphics[width=\columnwidth]{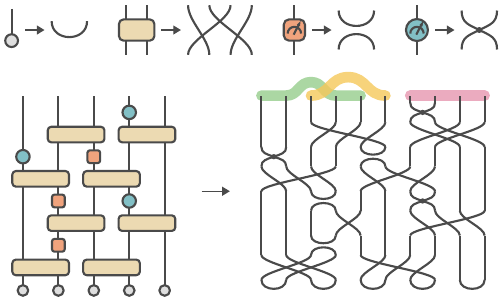}
  \caption{Representation of the circuit and its mapping to a graphical model. Top: mapping of elementary circuit components. Bottom: mapping of the full circuit (here represented with open boundaries for clarity). The dynamics comprises two-qubit gates in a brickwall pattern, recorded measurements (orange squares) and dephasing events (teal circles). The Majorana clusters (each represented by a colored stripe) are obtained by tracking the connectivity of the Majorana endpoints at the final time through the graph.}
  \label{f:circuit}
\end{figure}

Monitored random quantum circuits offer a natural setting for SWSSB. When part of the measurement outcomes is not recorded, the corresponding measurements act as dephasing channels and the quantum trajectories become mixed~\cite{hauser2025}. If the gates and measurements respect a symmetry, these trajectories retain it and can exhibit SWSSB. This framework connects directly to MIPTs, recovered in the pure case, and allows to probe the robustness of measurement-induced phases against decoherence~\cite{paviglianiti2025_2}. Exact results in this direction, however, are so far limited to measurement-only circuits~\cite{li2023,li2026,kuno2024}. Understanding SWSSB in monitored circuits with unitary dynamics, and characterizing the fate of MIPTs under dephasing, remain largely open.

In this Letter, we investigate SWSSB in random Clifford matchgate circuits~\cite{paviglianiti2026,lami2026,morralyepes2026} with measurements and dephasing. This system admits a powerful representation in terms of Majorana fermionic operators, providing an exact mapping to a model of Majorana clusters that merge and fragment (see Fig.~\ref{f:circuit}). Leveraging this description, which enables large-scale simulations and analytical insights, we show that the critical entangling Goldstone phase found for the MIPT in the pure case is unstable against dephasing, and gives way to a SWSSB phase for the $\mathbb{Z}_2$ parity symmetry of the fermions. Within the Majorana cluster picture, this phase corresponds to the formation of a macroscopic cluster with extensive size. This cluster disappears above a critical rate of recorded measurements, corresponding to a transition to a trivial phase in the universality class of 2D percolation. Our results show that any loss of the measurement record turns entanglement criticality into SWSSB, and provide an exactly tractable model of a SWSSB transition in circuits beyond the measurement-only case.

\textit{Model and cluster representation} -- We consider a system of $N$ qubits undergoing hybrid evolution generated by alternating layers of two-qubit Clifford matchgates~\cite{paviglianiti2026} and measurements. Denoting Pauli operators by $X, Y, Z$, let us introduce the Majorana operators $\gamma_{2j-1} = Z_1 \dots Z_{j-1} X_j$ and $\gamma_{2j} = Z_1 \dots Z_{j-1} Y_j$ through the standard Jordan-Wigner map~\cite{surace2022}, so that $\acomm{\gamma_\mu}{\gamma_\nu}=2\delta_{\mu,\nu}$. Matchgates correspond to the family of free-fermionic (Gaussian) unitaries $U_\mathrm{M}$ that implement an orthogonal rotation $Q\in \mathrm{SO}(2N)$ of the Majorana operators, i.e., $U_\mathrm{M}\gamma_\mu U_\mathrm{M}^\dagger = \sum_\nu Q_{\mu,\nu}\gamma_\nu$. Clifford matchgates are the Gaussian unitaries $U_\mathrm{CM}$ that are also Clifford~\cite{gottesman1998,aaronson2004}, and correspond to the special case where $Q$ is a signed permutation of the Majoranas acting as $U_\mathrm{CM}\gamma_\mu U_\mathrm{CM}^\dagger = \pm \gamma_{\sigma(\mu)}$, with $\sigma \in S_{2N}$. Restricting to two-qubit gates, which act on four Majoranas at once, there exist $192$ distinct Clifford matchgates, implementing $24$ unique permutations.

Beyond unitary gates, we consider projective measurements of $Z_j = -i \gamma_{2j-1}\gamma_{2j}$, distinguishing two cases: the measurement outcome $z=\pm$ can be recorded, in which case the state is projected by the projector $\Pi_j^z = (1-iz\gamma_{2j-1}\gamma_{2j})/2$, or discarded, corresponding to the application of a mixing channel $\mathcal{E}(\rho) = \Pi^+_j \rho \Pi^+_j + \Pi^-_j\rho \Pi^-_j$ (equivalent to dephasing) operating on the state's density matrix $\rho$. The full dynamics is obtained by alternating unitary layers, forming a brickwall structure, with monitoring layers, as illustrated in Fig.~\ref{f:circuit}: for the latter, each qubit undergoes a recorded measurement (orange squares) with probability $p_m$ or a dephasing event (teal circles) with probability $p_d$, where $p_m+p_d\leq 1$. Each instance of the circuit generates stochastic mixed-state trajectories, as the outcomes of the recorded measurements are random. In all calculations presented, we assume periodic boundary conditions in the Majorana description.

The hybrid evolution described above can be captured exactly in terms of clusters of Majorana operators. Let us introduce a set of $K\leq N$ clusters $\mathcal{C}_k$ of even size $|\mathcal{C}_k|=2 n_k$, $n_k \in \mathbb{N}$, that provide a non-overlapping partition of $\{1,\dots, 2N\}$. We define a Majorana cluster state as
\begin{equation}\label{cluster_state}
    \rho = \frac{1}{2^N}\prod_{k=1}^K \left(1 + (-1)^{s_k} i^{n_k}\prod_{\mu\in\mathcal{C}_k}\gamma_\mu\right),
\end{equation}
where $s_k=0,1$ provides signs $(-1)^{s_k}= \pm 1$ that are not important for the quantities we are going to focus on. Each element of the above product corresponds to a parity cluster: the overall state is the maximally mixed state within the symmetry sector specified by the collection of cluster parities, encoded in $s_k$. When all clusters have size two ($n_k=1$ $\forall k$), $\rho$ is a pure Gaussian stabilizer state, and the Majorana pairs reduce to the arcs discussed in Refs.~\cite{paviglianiti2026,lami2026}. In contrast, for any $n_k>1$ the state is mixed and no longer Gaussian.

\begin{figure*}[t!]
  \includegraphics[width=\textwidth]{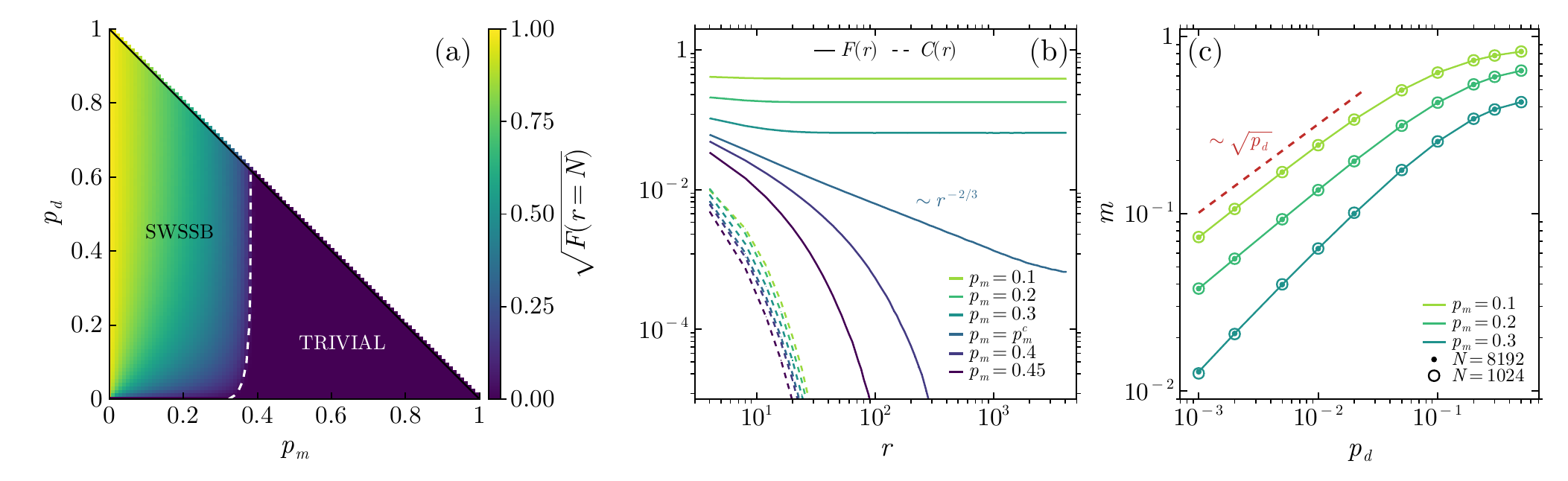}
  \caption{SWSSB transition emerging from the competition between recorded measurements and dephasing. (a) Phase diagram of the model featuring a SWSSB phase and a trivial one, obtained from $\sqrt{F(r=N)}$. The dashed curve marks the critical line. Data shown for $N=1024$, averaged over $200$ random realizations. (b) Comparison between the standard and fidelity correlators at $p_d=0.1$ for different choices of $p_m$. At the critical point $p_m^c(p_d=0.1)\approx 0.3705$, $F(r)$ decays as a power law with fitted exponent $\approx 0.67$, compatible with $2/3$. Data for $N=4096$, averaged over $5000$ random realizations. (c) Macroscopic cluster density $m$ as a function of $p_d$ for different choices of $p_m$. The dashed line provides a reference for the scaling $\sim \sqrt{p_d}$. Data for $N=1024, 8192$, averaged over $1000$ random realizations.}
  \label{f:phase_diagram}
\end{figure*}

Using the initial state $\rho_0 = (\ket{0}\bra{0})^{\otimes N} = \prod_{j=1}^N (1-i\gamma_{2j-1}\gamma_{2j})/2$, corresponding to the choice $\mathcal{C}_k = \{2k-1,2k\}$, the state produced by the dynamics will always be a cluster state in the form of Eq.~\eqref{cluster_state}. The different operations of the circuit act on clusters as follows (see Supplementary Material for the detailed proofs, and Fig.~\ref{f:circuit} for the graphical mapping).
\begin{itemize}
    \item Unitary gates permute Majorana indices, updating the elements of each cluster without changing their sizes. Graphically, we represent each gate as a four-Majorana permutation, in which crossing lines pass through each other without interacting.
    \item A recorded measurement of $-i\gamma_{2j-1}\gamma_{2j}$ merges the clusters $\mathcal{C}_1$ and $\mathcal{C}_2$ containing indices $2j-1$ and $2j$ and then extracts the pair $\Tilde{\mathcal{C}}=\{2j-1,2j\}$ into a new cluster. This corresponds to the operation $\mathcal{C}_1, \mathcal{C}_2 \to \Tilde{\mathcal{C}}, (\mathcal{C}_1\cup \mathcal{C}_2)\setminus \Tilde{\mathcal{C}}$. If $2j-1$ and $2j$ already belong to the same cluster, the measurement just extracts them. Graphically, we represent this event with a cap (connecting two existing Majoranas) followed by a cup (creating a new pair). The measurement outcome only affects the variables $s_k$, but it does not change the cluster geometry.
    \item A dephasing event on site $j$ simply merges the clusters containing $2j-1$ and $2j$ (nothing happens if they coincide), connecting them as $\mathcal{C}_1,\mathcal{C}_2\to\mathcal{C}_1\cup\mathcal{C}_2$. Graphically, we represent it as a crossing graph where lines are glued at the crossing point.
\end{itemize}
Through this picture, the circuit can be mapped exactly to a graph of Majorana worldlines, as shown in Fig.~\ref{f:circuit}. This description generalizes the class of completely packed loop models with crossings~\cite{nahum2013} by adding four-leg vertices~\cite{wang2015}, corresponding to the dephasing events. To find the clusters describing the state at any given point, it is sufficient to check which endpoints are connected by the resulting graph.

\textit{Correlators and SWSSB} -- The monitored circuit considered preserves the fermionic parity $P=(-i)^N\prod_{\mu=1}^{2N}\gamma_\mu$ in every trajectory, which constitutes a strong $\mathbb{Z}_2$ symmetry: $\rho$ is always a mixture of pure states with equal parity. SWSSB happens when the charged operators $\gamma_\mu$ exhibit long-range order visible only in \emph{nonlinear} correlators of the density matrix~\cite{lessa2025}. This mechanism is detected by comparing the two-point Majorana correlator $C_{\mu,\nu} = -i\Tr(\rho \gamma_\mu \gamma_\nu)$ with the fidelity correlator $F_{\mu,\nu} = \Tr\left(\sqrt{\rho^{1/2}\gamma_\mu\gamma_\nu\rho\gamma_\nu\gamma_\mu\rho^{1/2}}\right)$~\footnote{Other probes of SWSSB have been proposed in the literature, most notably the Rényi correlators $R^{(\alpha)}_{\mu,\nu} = \Tr(\rho^{\alpha/2} \gamma_\mu\gamma_\nu \rho^{\alpha/2} \gamma_\nu\gamma_\mu)/\Tr(\rho^\alpha)$ with $\alpha=1,2$. For cluster states, it is easily seen that they are both equal to the fidelity correlator.}. Specifically, SWSSB is said to occur if $\lim_{|\mu-\nu|\to\infty}C_{\mu,\nu}= 0$ while $\lim_{|\mu-\nu|\to\infty}F_{\mu,\nu}\neq 0$.

Both these correlators can be evaluated exactly from the knowledge of the clusters $\mathcal{C}_k$. Here we summarize the main results, and their derivation is provided in the Supplementary Material. The two-point Majorana correlator $C_{\mu,\nu}$ is non-zero only if there exists a cluster $\mathcal{C}_k = \{\mu,\nu\}$ without any other element, in which case $C_{\mu,\nu}= \pm 1$~\footnote{In the following, we will only ever consider $|C_{\mu,\nu}|$, and thus its sign is never needed.}. In contrast, $F_{\mu,\nu}=1$ if there exists a cluster $\mathcal{C}$ containing $\mu$ and $\nu$, and possibly other elements as well; if $\mu$ and $\nu$ are in different clusters, $F_{\mu,\nu}=0$ instead. This calculation is enabled by the observation that $\rho^{1/2} = \rho/\sqrt{\Tr(\rho^2)}$ for cluster states, with $\Tr(\rho^2) = \prod_k 2^{1-n_k}$.

Since the dynamics is stochastic, correlators must first be computed at the level of each individual realization and only then averaged over the ensemble, instead of evaluating them on the average density matrix. Specifically, for $A \equiv C,F$ we introduce the average correlators $A(r) = \frac{1}{2N}\mathds{E}\left[\sum_{\mu=1}^{2N}|A_{\mu,\mu+r}|\right]$, where $\mathds{E}[\dots]$ denotes the ensemble average over random circuit realizations, and $\mu+r$ is understood to loop periodically through the chain. The standard correlator must vanish at long distances: since each Majorana belongs to at most one pair, we have $\sum_{r}C(r)\leq 1$, which implies $\lim_{r\to\infty} C(r) = 0$. SWSSB is thus determined by the fidelity correlator alone: in order to have it, a macroscopic cluster $\mathcal{C}_{k^*}$ containing a finite fraction $m = \mathds{E}[n_{k^*}]/N$ of all Majoranas must form, in which case $\lim_{r\to\infty}F(r) = m^2$.

\textit{Phase diagram} -- To study the appearance of SWSSB, we generate random circuits of depth $T=4N$, which we find sufficient for the correlators and largest cluster density $m$ to relax to their late-time values. Throughout the dynamics, dephasing and recorded measurements compete by mixing and purifying the state, respectively. While dephasing merges neighboring clusters, measurements in the bulk of a large cluster remove pairs of Majoranas from it, thus shrinking its size. These opposing effects give rise to a dynamical phase transition between a SWSSB phase and a trivial one, as shown in Fig.~\ref{f:phase_diagram}(a). For $r=N$ (the maximal distance on a closed chain), we observe $F(N)>0$ for $p_m<p_m^c(p_d)$, whereas it vanishes beyond this critical line. The phase boundary can be extracted precisely by a crossing-point analysis of the conditional mutual information, a standard tool for mixed-state transitions~\cite{sang2025} (see Supplementary Material).

The critical line emerges from the critical point $p_m^c(0)$ found in the absence of dephasing, whose existence is known from previous works~\cite{merritt2023,paviglianiti2026}. At $p_d=0$, all clusters contain two Majoranas, and the system exhibits a critical Goldstone phase at low $p_m$ featuring delocalized Majorana pairs and an average entanglement entropy that scales as the square logarithm of the subsystem size~\cite{nahum2020,sang2021,fava2023}. In contrast, for $p_m>p_m^c(0)$ we have a short-ranged phase where the Majorana pairs remain localized and the entanglement entropy is bounded.

An alternative visualization of the SWSSB transition at fixed $p_d=0.1$ is provided in Fig.~\ref{f:phase_diagram}(b), which compares the standard correlator $C(r)$ with the fidelity correlator at different values of $p_m$. As expected, we observe that $C(r)$ always decays rapidly with the distance. Instead, $F(r)$ saturates at large $r$ for $p_m<p_m^c$, and vanishes exponentially for $p_m>p_m^c$. At the critical point, the fidelity correlator exhibits a power-law decay with an exponent approximately equal to $2/3$: this is compatible with 2D percolation~\cite{stauffer1992,cardy1984}, which we argue to be the universality class of the transition, as discussed below.

The SWSSB phase appears at any finite but arbitrarily small $p_d>0$, meaning that the Goldstone phase of the pure $p_d=0$ case is unstable. To see this, we evaluated the macroscopic cluster density $m$ as a function of $p_d$ for multiple values of $p_m<p_m^c$. This is presented in Fig.~\ref{f:phase_diagram}(c), which highlights a power-law behavior $m(p_d)\sim p_d^\theta$ with an exponent $\theta\gtrsim0.5$ that depends on $p_m$. In the plot, we show data for two values of $N$ to highlight that the fraction $m$ has converged with the system size. This instability is in line with numerical observations in $\mathbb{Z}_2$-symmetric weakly monitored dynamics~\cite{hauser2025}. 

This scaling can be understood qualitatively from a mean-field description. For $p_d\ll p_m\ll 1$, the unitary gates scramble the Majoranas between measurement events significantly. As a crude approximation, we may assume that they are permuted globally~\footnote{This corresponds to a fully connected version of the circuit, implementing a random permutation of all $2N$ Majoranas.} and track the total number of clusters. If both Majoranas of the measured operator $-i\gamma_{2j-1}\gamma_{2j}$ belong to the macroscopic cluster, which occurs with probability $m^2$, a recorded measurement increases the number of clusters by one, while dephasing leaves it unchanged. In contrast, if at least one Majorana is not in the macroscopic cluster, the two belong to different clusters with high probability: a recorded measurement then leaves the number unchanged, while dephasing reduces it by one. In the steady state, balancing the rates of gains and losses gives $p_m m^2 = p_d(1-m^2)$. This yields $m=\sqrt{p_d/(p_m+p_d)}\sim\sqrt{p_d}$ for $p_d\ll p_m$, which explains qualitatively the observed power law. Since the mean-field description assumes full delocalization, it neglects spatial correlations and cannot capture the transition.

\begin{figure}[t!]
  \includegraphics[width=\columnwidth]{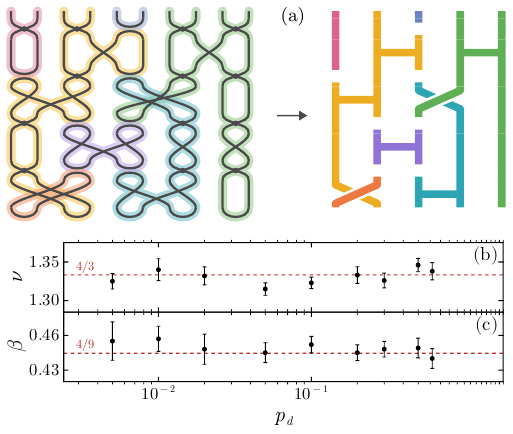}
  \caption{Characterization of the percolation universality class of the SWSSB transition. (a) Illustration of the exact mapping to percolation for $p_m+p_d=1$: different colors highlight the graph connectivity realized by Majorana pairs. (b, c) Numerical results for the critical exponents $\nu$ and $\beta$, obtained from the scaling collapse of $m$ as a function of $p_m-p_m^c(p_d)$ for multiple $p_d$. The rightmost point is obtained along the boundary line varying $p_m$ with $p_d=1-p_m$, and is presented at $p_d = 1-p_m^c$. The dashed red lines provide references for the percolation exponents. The collapse uses $N\in [1024,8192]$ and $5000$ random realizations for each parameter choice.}
  \label{f:percolation}
\end{figure}

\textit{Percolation universality class} -- The occurrence of SWSSB has been studied in measurement-only versions of the circuits considered here~\cite{li2023,li2026}, which map to loop models with four-leg vertices but without crossings. In these models, the circuit can be mapped exactly to 2D percolation, allowing for an exact characterization of the universality class. In our case, however, this correspondence is not clear in general: for instance, crossings play a crucial role for $p_d=0$, as they stabilize an extended Goldstone phase instead of a single critical point~\cite{paviglianiti2026,nahum2020,sang2021,fava2023}. We now provide evidence that the universality class of the SWSSB transition observed here remains that of 2D percolation across the full critical line, even though the underlying lattice is non-planar.

An exact mapping to percolation holds along the boundary line $p_m+p_d=1$, where all sites are either measured or dephased after each unitary layer. This is graphically illustrated in Fig.~\ref{f:percolation}(a). Due to the geometry of the loops, the Majoranas $\gamma_{2j-1}$ and $\gamma_{2j}$ of site $j$ always belong to the same cluster after each monitoring layer. We assign a vertical line to each $j$, propagating with its Majorana pair. An entangling unitary gate that moves $\gamma_{2j-1}$ and $\gamma_{2j}$ to different physical sites bridges lines horizontally. A swapping gate that moves both Majoranas by one site produces a crossing. A recorded measurement creates a gap that disrupts the vertical propagation, whereas a dephasing event keeps it intact. These rules map the circuit onto a non-planar 2D lattice over which bonds percolate. Below $p_m^c$, an infinite-length path appears connecting an extensive number of Majoranas and thus forming the macroscopic cluster. In contrast, the frequent cuts for $p_m>p_m^c$ stop the propagation and keep clusters finite. 

Away from the boundary $p_m+p_d=1$, the exact mapping is no longer available. We investigate the universality class by studying the finite-size scaling behavior of the density $m$, which serves as the order parameter, in the neighborhood of the critical line. Specifically, fixing $p_d$, we assume the standard finite-size scaling ansatz
\begin{equation}\label{scaling}
    m(p_m,N) = N^{-\beta/\nu}f((p_m-p_m^c(p_d))N^{1/\nu}),
\end{equation}
where $\nu$ is the correlation-length exponent that characterizes the divergence $\xi \sim |p_m-p_m^c|^{-\nu}$, $\beta$ is the order-parameter exponent defined by $m\sim |p_m-p_m^c|^{\beta}$ for $p_m<p_m^c$~\footnote{The final-time Majorana operators lie on the top edge of the spacetime lattice, and thus $m$ is a surface property of the percolating cluster. For this reason, the relevant $\beta$ here corresponds to the order parameter's \emph{surface} exponent, not the bulk one.}, and $f$ is a scaling function. If the universality class remains 2D percolation even for $p_m+p_d<1$, $\nu$ and $\beta$ should be $4/3$ and $4/9$, respectively~\cite{stauffer1992,cardy1984}. Treating $p_m^c$, $\nu$, and $\beta/\nu$ as free parameters, we perform a finite-size scaling collapse analysis (details in the Supplementary Material) to extract the critical exponents, which are presented in Fig.~\ref{f:percolation}(b, c). Both $\nu$ and $\beta$ appear compatible with the percolation values across the range of values of $p_d$ considered. Even though the exact mapping applies only to the boundary line $p_m+p_d=1$, the transition appears to lie in the percolation universality class along the full critical line. At $p_m=p_m^c$, the density $m$ decays as $\sim N^{-1/3}$ (from Eq.~\eqref{scaling}). The fidelity correlator carries twice the scaling dimension of $m$, matching the power-law behavior $F(r)\sim r^{-2/3}$ observed in Fig.~\ref{f:phase_diagram}(b).

\textit{Conclusions} -- We have investigated the hybrid dynamics of monitored Clifford matchgate circuits, showing that any finite dephasing makes the Goldstone critical phase of the pure-state case unstable, and produces a SWSSB phase. Leveraging the exact mapping to a model of clusters that can merge and split, we have shown that this phase corresponds to the formation of a macroscopic Majorana cluster, which disappears critically beyond $p_m^c(p_d)$, where frequent recorded measurements fragment the clusters. The universality class of this transition is compatible with 2D percolation, and can be shown exactly along the boundary line $p_m+p_d=1$ where an explicit mapping holds.

Our model provides a minimal, efficiently simulable setup to study SWSSB in hybrid circuits, extending previous studies of measurement-only dynamics~\cite{li2023,li2026,kuno2024}. Since the dynamics comprises only Clifford unitaries and mid-circuit projective measurements, the experimental test of these results is within reach of current platforms: the issue of postselection, usually required by the recorded monitoring, is overcome by tracking classically the signs of the cluster parities, thus enabling, in principle, the verification of SWSSB ordering without this overhead. As this approach relies on the knowledge of the circuit, it does not conflict with the hardness of state-agnostic SWSSB detection shown in Ref.~\cite{feng2025}.

The setup presented here offers natural generalizations to other circuit families, which are interesting extensions left for future work. The unitary dynamics can be promoted to non-Gaussian Clifford gates that preserve the $\mathbb{Z}_2$ symmetry. This keeps the efficient simulability of the evolution, but breaks the Majorana cluster picture, as now unitaries can change the weight of Majorana strings. This will likely affect the phase diagram, whose entangling phase is different already at $p_d=0$, and the universality class of the SWSSB transition. Considering non-Clifford matchgates is instead more challenging, as dephasing already breaks Gaussianity and efficient simulability is lost without the stabilizer structure~\cite{hauser2025}. It will also be interesting to consider long-range gates, which interpolate between the local circuit and the fully connected limit, where the mean-field description predicts SWSSB for all $p_m$. Since Majorana delocalization facilitates clustering, this raises the question of whether the trivial phase survives.

\textit{Acknowledgements} -- I thank Vincenzo Savona for useful discussions, and Guglielmo Lami, Emanuele Tirrito, and Xhek Turkeshi for collaborations on related topics. 

\textit{AI usage disclosure} -- Claude Opus 5.5 was used to assist in writing the code, cross-checking analytical and numerical results, and proofreading the manuscript. The author verified the outputs and takes responsibility for their accuracy.

\bibliography{biblio}

@article{skinner2019,
  title = {{Measurement-Induced Phase Transitions in the Dynamics of Entanglement}},
  author = {Skinner, Brian and Ruhman, Jonathan and Nahum, Adam},
  journal = {Phys. Rev. X},
  volume = {9},
  issue = {3},
  pages = {031009},
  numpages = {21},
  year = {2019},
  month = {Jul},
  publisher = {American Physical Society},
  doi = {10.1103/PhysRevX.9.031009},
  url = {https://link.aps.org/doi/10.1103/PhysRevX.9.031009}
}

@misc{hauser2025,
      title={{Information dynamics and symmetry breaking in generic monitored $\mathbb{Z}_2$-symmetric open quantum systems}}, 
      author={Jacob Hauser and Ali Lavasani and Sagar Vijay and Matthew P. A. Fisher},
      year={2025},
      eprint={2512.03031},
      archivePrefix={arXiv},
      primaryClass={quant-ph},
      url={https://arxiv.org/abs/2512.03031}, 
}

@article{sang2021,
  title = {{Entanglement Negativity at Measurement-Induced Criticality}},
  author = {Sang, Shengqi and Li, Yaodong and Zhou, Tianci and Chen, Xiao and Hsieh, Timothy H. and Fisher, Matthew P. A.},
  journal = {PRX Quantum},
  volume = {2},
  issue = {3},
  pages = {030313},
  numpages = {23},
  year = {2021},
  month = {Jul},
  publisher = {American Physical Society},
  doi = {10.1103/PRXQuantum.2.030313},
  url = {https://link.aps.org/doi/10.1103/PRXQuantum.2.030313}
}

@article{li2019,
  title = {Measurement-driven entanglement transition in hybrid quantum circuits},
  author = {Li, Yaodong and Chen, Xiao and Fisher, Matthew P. A.},
  journal = {Phys. Rev. B},
  volume = {100},
  issue = {13},
  pages = {134306},
  numpages = {26},
  year = {2019},
  month = {Oct},
  publisher = {American Physical Society},
  doi = {10.1103/PhysRevB.100.134306},
  url = {https://link.aps.org/doi/10.1103/PhysRevB.100.134306}
}

@article{ma2025,
  title = {{Topological Phases with Average Symmetries: The Decohered, the Disordered, and the Intrinsic}},
  author = {Ma, Ruochen and Zhang, Jian-Hao and Bi, Zhen and Cheng, Meng and Wang, Chong},
  journal = {Phys. Rev. X},
  volume = {15},
  issue = {2},
  pages = {021062},
  numpages = {33},
  year = {2025},
  month = {May},
  publisher = {American Physical Society},
  doi = {10.1103/PhysRevX.15.021062},
  url = {https://link.aps.org/doi/10.1103/PhysRevX.15.021062}
}

@article{paviglianiti2026,
  title = {{Emergence of Generic Entanglement Structure in Doped Matchgate Circuits}},
  author = {Paviglianiti, Alessio and Lumia, Luca and Tirrito, Emanuele and Silva, Alessandro and Collura, Mario and Turkeshi, Xhek and Lami, Guglielmo},
  journal = {Phys. Rev. Lett.},
  volume = {136},
  issue = {2},
  pages = {020403},
  numpages = {11},
  year = {2026},
  month = {Jan},
  publisher = {American Physical Society},
  doi = {10.1103/w97w-7zny},
  url = {https://link.aps.org/doi/10.1103/w97w-7zny}
}

@article{morralyepes2026,
  doi = {10.22331/q-2026-04-28-2087},
  url = {https://doi.org/10.22331/q-2026-04-28-2087},
  title = {Disentangling strategies and entanglement transitions in unitary circuit games with matchgates},
  author = {Morral-Yepes, Ra{\'{u}}l and Langer, Marc and Gammon-Smith, Adam and Kraus, Barbara and Pollmann, Frank},
  journal = {{Quantum}},
  issn = {2521-327X},
  publisher = {{Verein zur F{\"{o}}rderung des Open Access Publizierens in den Quantenwissenschaften}},
  volume = {10},
  pages = {2087},
  month = apr,
  year = {2026}
}

@article{fisher2023,
   author = "Fisher, Matthew P. A. and Khemani, Vedika and Nahum, Adam and Vijay, Sagar",
   title = "Random Quantum Circuits", 
   journal= "Annual Review of Condensed Matter Physics",
   year = "2023",
   volume = "14",
   number = "Volume 14, 2023",
   pages = "335-379",
   doi = "https://doi.org/10.1146/annurev-conmatphys-031720-030658",
   url = "https://www.annualreviews.org/content/journals/10.1146/annurev-conmatphys-031720-030658",
   publisher = "Annual Reviews",
   issn = "1947-5462",
   type = "Journal Article",
}

@article{merritt2023,
  title = {Entanglement transitions with free fermions},
  author = {Merritt, Joseph and Fidkowski, Lukasz},
  journal = {Phys. Rev. B},
  volume = {107},
  issue = {6},
  pages = {064303},
  numpages = {9},
  year = {2023},
  month = {Feb},
  publisher = {American Physical Society},
  doi = {10.1103/PhysRevB.107.064303},
  url = {https://link.aps.org/doi/10.1103/PhysRevB.107.064303}
}

@article{feng2025,
  title = {{Hardness of Observing Strong-to-Weak Symmetry Breaking}},
  author = {Feng, Xiaozhou and Cheng, Zihan and Ippoliti, Matteo},
  journal = {Phys. Rev. Lett.},
  volume = {135},
  issue = {20},
  pages = {200402},
  numpages = {7},
  year = {2025},
  month = {Nov},
  publisher = {American Physical Society},
  doi = {10.1103/1xzd-g9s5},
  url = {https://link.aps.org/doi/10.1103/1xzd-g9s5}
}

@book{stauffer1992,
title = "Introduction to percolation theory",
author = "Dietrich Stauffer and Amnon Aharony",
year = "1992",
isbn = "9780748400270",
publisher = "Taylor \& Francis",
edition = "2nd",
}

@article{buca2012,
doi = {10.1088/1367-2630/14/7/073007},
url = {https://doi.org/10.1088/1367-2630/14/7/073007},
year = {2012},
month = {jul},
publisher = {IOP Publishing},
volume = {14},
number = {7},
pages = {073007},
author = {Buča, Berislav and Prosen, Tomaž},
title = {{A note on symmetry reductions of the Lindblad equation: transport in constrained open spin chains}},
journal = {New Journal of Physics},
}

@article{sang2025,
  title = {{Stability of Mixed-State Quantum Phases via Finite Markov Length}},
  author = {Sang, Shengqi and Hsieh, Timothy H.},
  journal = {Phys. Rev. Lett.},
  volume = {134},
  issue = {7},
  pages = {070403},
  numpages = {7},
  year = {2025},
  month = {Feb},
  publisher = {American Physical Society},
  doi = {10.1103/PhysRevLett.134.070403},
  url = {https://link.aps.org/doi/10.1103/PhysRevLett.134.070403}
}

@article{ippoliti2021,
  title = {{Entanglement Phase Transitions in Measurement-Only Dynamics}},
  author = {Ippoliti, Matteo and Gullans, Michael J. and Gopalakrishnan, Sarang and Huse, David A. and Khemani, Vedika},
  journal = {Phys. Rev. X},
  volume = {11},
  issue = {1},
  pages = {011030},
  numpages = {23},
  year = {2021},
  month = {Feb},
  publisher = {American Physical Society},
  doi = {10.1103/PhysRevX.11.011030},
  url = {https://link.aps.org/doi/10.1103/PhysRevX.11.011030}
}

@article{gullans2020,
  title = {{Dynamical Purification Phase Transition Induced by Quantum Measurements}},
  author = {Gullans, Michael J. and Huse, David A.},
  journal = {Phys. Rev. X},
  volume = {10},
  issue = {4},
  pages = {041020},
  numpages = {28},
  year = {2020},
  month = {Oct},
  publisher = {American Physical Society},
  doi = {10.1103/PhysRevX.10.041020},
  url = {https://link.aps.org/doi/10.1103/PhysRevX.10.041020}
}

@article{sierant2022,
  title = {Measurement-induced phase transitions in $(d+1)$-dimensional stabilizer circuits},
  author = {Sierant, Piotr and Schir{\`o}, Marco and Lewenstein, Maciej and Turkeshi, Xhek},
  journal = {Phys. Rev. B},
  volume = {106},
  issue = {21},
  pages = {214316},
  numpages = {20},
  year = {2022},
  month = {Dec},
  publisher = {American Physical Society},
  doi = {10.1103/PhysRevB.106.214316},
  url = {https://link.aps.org/doi/10.1103/PhysRevB.106.214316}
}

@article{paviglianiti2023,
  title = {{Multipartite entanglement in the measurement-induced phase transition of the quantum Ising chain}},
  author = {Paviglianiti, Alessio and Silva, Alessandro},
  journal = {Phys. Rev. B},
  volume = {108},
  issue = {18},
  pages = {184302},
  numpages = {7},
  year = {2023},
  month = {Nov},
  publisher = {American Physical Society},
  doi = {10.1103/PhysRevB.108.184302},
  url = {https://link.aps.org/doi/10.1103/PhysRevB.108.184302}
}

@article{agrawal2022,
  title = {{Entanglement and Charge-Sharpening Transitions in U(1) Symmetric Monitored Quantum Circuits}},
  author = {Agrawal, Utkarsh and Zabalo, Aidan and Chen, Kun and Wilson, Justin H. and Potter, Andrew C. and Pixley, J. H. and Gopalakrishnan, Sarang and Vasseur, Romain},
  journal = {Phys. Rev. X},
  volume = {12},
  issue = {4},
  pages = {041002},
  numpages = {29},
  year = {2022},
  month = {Oct},
  publisher = {American Physical Society},
  doi = {10.1103/PhysRevX.12.041002},
  url = {https://link.aps.org/doi/10.1103/PhysRevX.12.041002}
}

@article{barratt2022,
  title = {{Field Theory of Charge Sharpening in Symmetric Monitored Quantum Circuits}},
  author = {Barratt, Fergus and Agrawal, Utkarsh and Gopalakrishnan, Sarang and Huse, David A. and Vasseur, Romain and Potter, Andrew C.},
  journal = {Phys. Rev. Lett.},
  volume = {129},
  issue = {12},
  pages = {120604},
  numpages = {7},
  year = {2022},
  month = {Sep},
  publisher = {American Physical Society},
  doi = {10.1103/PhysRevLett.129.120604},
  url = {https://link.aps.org/doi/10.1103/PhysRevLett.129.120604}
}

@article{nahum2020,
  title = {{Entanglement and dynamics of diffusion-annihilation processes with Majorana defects}},
  author = {Nahum, Adam and Skinner, Brian},
  journal = {Phys. Rev. Res.},
  volume = {2},
  issue = {2},
  pages = {023288},
  numpages = {23},
  year = {2020},
  month = {Jun},
  publisher = {American Physical Society},
  doi = {10.1103/PhysRevResearch.2.023288},
  url = {https://link.aps.org/doi/10.1103/PhysRevResearch.2.023288}
}

@article{fava2023,
  title = {{Nonlinear Sigma Models for Monitored Dynamics of Free Fermions}},
  author = {Fava, Michele and Piroli, Lorenzo and Swann, Tobias and Bernard, Denis and Nahum, Adam},
  journal = {Phys. Rev. X},
  volume = {13},
  issue = {4},
  pages = {041045},
  numpages = {33},
  year = {2023},
  month = {Dec},
  publisher = {American Physical Society},
  doi = {10.1103/PhysRevX.13.041045},
  url = {https://link.aps.org/doi/10.1103/PhysRevX.13.041045}
}

@article{fux2024,
  title = {Entanglement -- nonstabilizerness separation in hybrid quantum circuits},
  author = {Fux, Gerald E. and Tirrito, Emanuele and Dalmonte, Marcello and Fazio, Rosario},
  journal = {Phys. Rev. Res.},
  volume = {6},
  issue = {4},
  pages = {L042030},
  numpages = {6},
  year = {2024},
  month = {Oct},
  publisher = {American Physical Society},
  doi = {10.1103/PhysRevResearch.6.L042030},
  url = {https://link.aps.org/doi/10.1103/PhysRevResearch.6.L042030}
}

@article{paviglianiti2025,
  title = {{Estimating Nonstabilizerness Dynamics Without Simulating It}},
  author = {Paviglianiti, Alessio and Lami, Guglielmo and Collura, Mario and Silva, Alessandro},
  journal = {PRX Quantum},
  volume = {6},
  issue = {3},
  pages = {030320},
  numpages = {17},
  year = {2025},
  month = {Aug},
  publisher = {American Physical Society},
  doi = {10.1103/msm2-vmg7},
  url = {https://link.aps.org/doi/10.1103/msm2-vmg7}
}

@article{bejan2024,
  title = {{Dynamical Magic Transitions in Monitored Clifford+$T$ Circuits}},
  author = {Bejan, Mircea and McLauchlan, Campbell and Béri, Benjamin},
  journal = {PRX Quantum},
  volume = {5},
  issue = {3},
  pages = {030332},
  numpages = {30},
  year = {2024},
  month = {Aug},
  publisher = {American Physical Society},
  doi = {10.1103/PRXQuantum.5.030332},
  url = {https://link.aps.org/doi/10.1103/PRXQuantum.5.030332}
}

@article{turkeshi2021,
  title = {{Measurement-induced entanglement transitions in the quantum Ising chain: From infinite to zero clicks}},
  author = {Turkeshi, Xhek and Biella, Alberto and Fazio, Rosario and Dalmonte, Marcello and Schir{\`o}, Marco},
  journal = {Phys. Rev. B},
  volume = {103},
  issue = {22},
  pages = {224210},
  numpages = {13},
  year = {2021},
  month = {Jun},
  publisher = {American Physical Society},
  doi = {10.1103/PhysRevB.103.224210},
  url = {https://link.aps.org/doi/10.1103/PhysRevB.103.224210}
}

@article{lumia2024,
  title = {{Measurement-induced transitions beyond Gaussianity: A single particle description}},
  author = {Lumia, Luca and Tirrito, Emanuele and Fazio, Rosario and Collura, Mario},
  journal = {Phys. Rev. Res.},
  volume = {6},
  issue = {2},
  pages = {023176},
  numpages = {10},
  year = {2024},
  month = {May},
  publisher = {American Physical Society},
  doi = {10.1103/PhysRevResearch.6.023176},
  url = {https://link.aps.org/doi/10.1103/PhysRevResearch.6.023176}
}

@misc{lami2026,
      title={{Fermionic Porter-Thomas statistics and their emergence in random matchgate circuits}}, 
      author={Guglielmo Lami},
      year={2026},
      eprint={2611.05479},
      archivePrefix={arXiv},
      primaryClass={quant-ph},
      url={https://arxiv.org/abs/2611.05479}, 
}

@article{surace2022,
	title = {{Fermionic Gaussian states: an introduction to numerical approaches}},
	author = {Surace, Jacopo and Tagliacozzo, Luca},
	journal = {SciPost Phys. Lect. Notes},
	year = {2022},
	publisher = {SciPost},
	doi = {10.21468/SciPostPhysLectNotes.54},
    url = {https://scipost.org/10.21468/SciPostPhysLectNotes.54},
    volume = {54},
    pages = {}
}

@article{lee2023,
  title = {{Quantum Criticality Under Decoherence or Weak Measurement}},
  author = {Lee, Jong Yeon and Jian, Chao-Ming and Xu, Cenke},
  journal = {PRX Quantum},
  volume = {4},
  issue = {3},
  pages = {030317},
  numpages = {20},
  year = {2023},
  month = {Aug},
  publisher = {American Physical Society},
  doi = {10.1103/PRXQuantum.4.030317},
  url = {https://link.aps.org/doi/10.1103/PRXQuantum.4.030317}
}

@article{wang2015,
  title = {{Completely packed $\mathrm{O}(n)$ loop models and their relation with exactly solved coloring models}},
  author = {Wang, Yougang and Guo, Wenan and Bl{\"o}te, Henk W. J.},
  journal = {Phys. Rev. E},
  volume = {91},
  issue = {3},
  pages = {032123},
  numpages = {22},
  year = {2015},
  month = {Mar},
  publisher = {American Physical Society},
  doi = {10.1103/PhysRevE.91.032123},
  url = {https://link.aps.org/doi/10.1103/PhysRevE.91.032123}
}

@misc{wang2026,
      title={{Strong-to-Weak Spontaneous Symmetry Breaking}}, 
      author={Chong Wang},
      year={2026},
      eprint={2606.02555},
      archivePrefix={arXiv},
      primaryClass={quant-ph},
      url={https://arxiv.org/abs/2606.02555}, 
}

@misc{zerba2025,
      title={Strong-to-weak symmetry breaking in monitored dipole conserving quantum circuits}, 
      author={Caterina Zerba and Sarang Gopalakrishnan and Michael Knap},
      year={2025},
      eprint={2512.14830},
      archivePrefix={arXiv},
      primaryClass={quant-ph},
      url={https://arxiv.org/abs/2512.14830}, 
}

@article{lessa2025,
  title = {{Strong-to-Weak Spontaneous Symmetry Breaking in Mixed Quantum States}},
  author = {Lessa, Leonardo A. and Ma, Ruochen and Zhang, Jian-Hao and Bi, Zhen and Cheng, Meng and Wang, Chong},
  journal = {PRX Quantum},
  volume = {6},
  issue = {1},
  pages = {010344},
  numpages = {24},
  year = {2025},
  month = {Mar},
  publisher = {American Physical Society},
  doi = {10.1103/PRXQuantum.6.010344},
  url = {https://link.aps.org/doi/10.1103/PRXQuantum.6.010344}
}

@article{sala2024,
  title = {{Spontaneous strong symmetry breaking in open systems: Purification perspective}},
  author = {Sala, Pablo and Gopalakrishnan, Sarang and Oshikawa, Masaki and You, Yizhi},
  journal = {Phys. Rev. B},
  volume = {110},
  issue = {15},
  pages = {155150},
  numpages = {28},
  year = {2024},
  month = {Oct},
  publisher = {American Physical Society},
  doi = {10.1103/PhysRevB.110.155150},
  url = {https://link.aps.org/doi/10.1103/PhysRevB.110.155150}
}

@article{weinstein2025,
  title = {{Efficient Detection of Strong-to-Weak Spontaneous Symmetry Breaking via the R\'enyi-1 Correlator}},
  author = {Weinstein, Zack},
  journal = {Phys. Rev. Lett.},
  volume = {134},
  issue = {15},
  pages = {150405},
  numpages = {7},
  year = {2025},
  month = {Apr},
  publisher = {American Physical Society},
  doi = {10.1103/PhysRevLett.134.150405},
  url = {https://link.aps.org/doi/10.1103/PhysRevLett.134.150405}
}

@misc{hauser2026,
      title={{Strong-to-Weak Symmetry Breaking in Open Quantum Systems: From Discrete Particles to Continuum Hydrodynamics}}, 
      author={Jacob Hauser and Kaixiang Su and Hyunsoo Ha and Jerome Lloyd and Thomas G. Kiely and Romain Vasseur and Sarang Gopalakrishnan and Cenke Xu and Matthew P. A. Fisher},
      year={2026},
      eprint={2602.16045},
      archivePrefix={arXiv},
      primaryClass={quant-ph},
      url={https://arxiv.org/abs/2602.16045}, 
}

@article{paviglianiti2025_2,
  doi = {10.22331/q-2025-06-24-1781},
  url = {https://doi.org/10.22331/q-2025-06-24-1781},
  title = {Breakdown of {M}easurement-{I}nduced {P}hase {T}ransitions {U}nder {I}nformation {L}oss},
  author = {Paviglianiti, Alessio and Di Fresco, Giovanni and Silva, Alessandro and Spagnolo, Bernardo and Valenti, Davide and Carollo, Angelo},
  journal = {{Quantum}},
  issn = {2521-327X},
  publisher = {{Verein zur F{\"{o}}rderung des Open Access Publizierens in den Quantenwissenschaften}},
  volume = {9},
  pages = {1781},
  month = jun,
  year = {2025}
}

@article{li2023,
  title = {{Decodable hybrid dynamics of open quantum systems with ${\mathbb{Z}}_{2}$ symmetry}},
  author = {Li, Yaodong and Fisher, Matthew P. A.},
  journal = {Phys. Rev. B},
  volume = {108},
  issue = {21},
  pages = {214302},
  numpages = {28},
  year = {2023},
  month = {Dec},
  publisher = {American Physical Society},
  doi = {10.1103/PhysRevB.108.214302},
  url = {https://link.aps.org/doi/10.1103/PhysRevB.108.214302}
}

@misc{li2026,
      title={{Relaxation Critical Dynamics of Strong-to-Weak Spontaneous Symmetry Breaking}}, 
      author={Jiaqiang Li and Xianquan Yan and Han-Ze Li and Shuai Yin and Shuo Liu},
      year={2026},
      eprint={2611.20581},
      archivePrefix={arXiv},
      primaryClass={quant-ph},
      url={https://arxiv.org/abs/2611.20581}, 
}

@article{kuno2024,
  title = {Strong-to-weak symmetry breaking states in stochastic dephasing stabilizer circuits},
  author = {Kuno, Yoshihito and Orito, Takahiro and Ichinose, Ikuo},
  journal = {Phys. Rev. B},
  volume = {110},
  issue = {9},
  pages = {094106},
  numpages = {12},
  year = {2024},
  month = {Sep},
  publisher = {American Physical Society},
  doi = {10.1103/PhysRevB.110.094106},
  url = {https://link.aps.org/doi/10.1103/PhysRevB.110.094106}
}

@misc{gottesman1998,
      title={{The Heisenberg Representation of Quantum Computers}}, 
      author={Daniel Gottesman},
      year={1998},
      eprint={quant-ph/9807006},
      archivePrefix={arXiv},
      url={https://arxiv.org/abs/quant-ph/9807006}, 
}

@article{cardy1984,
title = {Conformal invariance and surface critical behavior},
journal = {Nuclear Physics B},
volume = {240},
number = {4},
pages = {514-532},
year = {1984},
issn = {0550-3213},
doi = {https://doi.org/10.1016/0550-3213(84)90241-4},
url = {https://www.sciencedirect.com/science/article/pii/0550321384902414},
author = {John L. Cardy}
}

@article{aaronson2004,
  title = {Improved simulation of stabilizer circuits},
  author = {Aaronson, Scott and Gottesman, Daniel},
  journal = {Phys. Rev. A},
  volume = {70},
  issue = {5},
  pages = {052328},
  numpages = {14},
  year = {2004},
  month = {Nov},
  publisher = {American Physical Society},
  doi = {10.1103/PhysRevA.70.052328},
  url = {https://link.aps.org/doi/10.1103/PhysRevA.70.052328}
}

@article{nahum2013,
  title = {Loop models with crossings},
  author = {Nahum, Adam and Serna, P. and Somoza, A. M. and Ortu{\~n}o, M.},
  journal = {Phys. Rev. B},
  volume = {87},
  issue = {18},
  pages = {184204},
  numpages = {20},
  year = {2013},
  month = {May},
  publisher = {American Physical Society},
  doi = {10.1103/PhysRevB.87.184204},
  url = {https://link.aps.org/doi/10.1103/PhysRevB.87.184204}
}

\pagebreak
\widetext
\newpage
\begin{center}
\textbf{\Large Supplementary Material}
\end{center}

\setcounter{equation}{0}
\setcounter{figure}{0}
\setcounter{section}{0}

\makeatletter
\renewcommand \thesection{S\@arabic\c@section}
\renewcommand{\theequation}{S\arabic{equation}}
\renewcommand{\thefigure}{S\arabic{figure}}

In this Supplementary Material, we derive the update rules for the Majorana cluster formalism, show how correlators are evaluated from it, and provide details on the scaling analysis used to extract critical exponents.

\section{Majorana cluster formalism}

Here, we prove that the hybrid circuits discussed in the main text generate Majorana cluster states, we derive explicitly how recorded measurements and dephasing events act on clusters, and we show how to evaluate correlators.

We consider the following cases where a measurement of $-i\gamma_{2j-1}\gamma_{2j}$ is performed.
\begin{itemize}
    \item \textbf{Recorded measurement, same cluster}. Assume that the outcome $z$ is retained and that $2j-1$ and $2j$ belong to the same cluster $\mathcal{C}$. In this case, the contribution of this cluster to Eq.~\eqref{cluster_state} reads $\rho_\mathcal{C} =1+\gamma_{2j-1}\gamma_{2j}\Gamma$, where $\Gamma$ contains a phase and the collection of all other $2(n-1)$ Majoranas in the cluster. We have $\comm{\gamma_{2j-1}}{\Gamma} = \comm{\gamma_{2j}}{\Gamma} = 0$. The projectors $\Pi_j^z = (1-iz\gamma_{2j-1}\gamma_{2j})/2$ act only on $\mathcal{\rho_\mathcal{C}}$, and commute with all others. We find
    \begin{equation}\label{projected_same}
        \Pi_j^z \rho_\mathcal{C}\Pi_j^z = \frac{1}{2}(1-iz\gamma_{2j-1} \gamma_{2j}) (1+iz \Gamma),
    \end{equation}
    which shows that $\mathcal{C}$ is split into two smaller clusters, one comprising only the pair $2j-1, 2j$ and the other containing all other elements. The overall factor $1/2$ corresponds to the probability of measuring the outcome $z$, which is independent of the state if $\Gamma$ contains at least two Majoranas, and is removed by normalization. In contrast, if the original cluster is exactly $\mathcal{C}=\{2j-1,2j\}$, then $\rho_\mathcal{C}$ is either $(\ket{0}\bra{0})_j$ or $(\ket{1}\bra{1})_j$, and the measurement leaves it unchanged.

    \item \textbf{Recorded measurement, different clusters}. Assume now that the outcome $z$ is retained, but Majoranas $2j-1$ and $2j$ belong to different clusters $\mathcal{C}_{1,2}$. Introduce $\rho_{\mathcal{C}_1} = 1+\gamma_{2j-1}\Gamma_1$ and $\rho_{\mathcal{C}_2} = 1+\gamma_{2j}\Gamma_2$, where now $\acomm{\gamma_{2j-1}}{\Gamma_{1,2}}=\acomm{\gamma_{2j}}{\Gamma_{1,2}}=0$ because $\Gamma_{1,2}$ contain an odd number of Majoranas each. We have
    \begin{equation}
        \Pi_j^z \rho_{\mathcal{C}_1}\rho_{\mathcal{C}_2}\Pi_j^z = \frac{1}{2}(1-iz\gamma_{2j-1} \gamma_{2j}) (1-iz \Gamma_1\Gamma_2),
    \end{equation}
    confirming that the measurement merges the original clusters and extracts the pair $2j-1, 2j$. Again, the factor $1/2$ provides the measurement probability.
    \item \textbf{Dephasing event, same cluster}. We consider the case where the measurement outcome is disregarded, and the state becomes an equal mixture of both possibilities. The final state can be obtained by summing Eq.~\eqref{projected_same} over $z=\pm$, i.e.,
    \begin{equation}
        \Pi_j^+ \rho_\mathcal{C}\Pi_j^+ + \Pi_j^- \rho_\mathcal{C}\Pi_j^- = 1+\gamma_{2j-1}\gamma_{2j} \Gamma = \rho_\mathcal{C},
    \end{equation}
    which leaves the state unchanged.

    \item \textbf{Dephasing event, different clusters}. Finally, assume that the outcome is disregarded, but Majoranas $2j-1$ and $2j$ belong to different clusters. We have
    \begin{equation}
        \Pi_j^+ \rho_{\mathcal{C}_1}\rho_{\mathcal{C}_2}\Pi_j^+ + \Pi_j^- \rho_{\mathcal{C}_1}\rho_{\mathcal{C}_2}\Pi_j^- = 1-\gamma_{2j-1}\gamma_{2j} \Gamma_1\Gamma_2,
    \end{equation}
    showing that the two initial clusters merge.
\end{itemize}
Since the dynamics starts from a (pure) cluster state and the unitary evolution only permutes Majoranas, it follows that the state will be a cluster state at all times.

Let us move to the calculation of the standard correlator $C_{\mu,\nu} = -i \Tr(\rho\gamma_\mu\gamma_\nu)$. Similarly to before, the calculation can be reduced to the cluster contributions that cover $\mu$ and $\nu$. If there exists $\mathcal{C} = \{\mu,\nu\}$, so that $\rho_\mathcal{C} = 1+(-1)^s i \gamma_\mu \gamma_\nu$, we have $C_{\mu,\nu} = -(-1)^s$. In all other cases, using the fact that strings of Majorana operators different from the identity are traceless, the correlator always vanishes.

To compute the fidelity correlator $F_{\mu,\nu} = \Tr\left(\sqrt{\rho^{1/2}\gamma_\mu\gamma_\nu\rho\gamma_\nu\gamma_\mu\rho^{1/2}}\right)$, we first observe that $\rho^{1/2} = \rho/\sqrt{\Tr \rho^2}$, which is easily checked. The purity is given by $\Tr \rho^2 = \prod_k 2^{1-n_k}$. This yields
\begin{equation}
    F_{\mu,\nu} = \frac{\Tr\left(\sqrt{\rho \gamma_\mu \gamma_\nu \rho \gamma_\nu \gamma_\mu \rho}\right)}{\sqrt{\Tr\rho^2}}.
\end{equation}
We then distinguish two cases. (i) If $\mu$ and $\nu$ belong to the same cluster $\mathcal{C}$ with $\rho_\mathcal{C} = 1+\gamma_\mu \gamma_\nu \Gamma$, we have $\gamma_\mu \gamma_\nu \rho \gamma_\nu \gamma_\mu = \rho$. As a consequence, $F_{\mu,\nu} = \Tr(\rho^{3/2})/\sqrt{\Tr(\rho^2)} = \Tr\rho = 1$. (ii) If $\mu$ and $\nu$ belong to different clusters $\mathcal{C}_{1,2}$ with $\rho_{\mathcal{C}_1} = 1+\gamma_\mu\Gamma_1$ and $\rho_{\mathcal{C}_2} = 1+\gamma_\nu\Gamma_2$, we find
\begin{equation}
    \gamma_\mu\gamma_\nu \rho_{\mathcal{C}_1}\rho_{\mathcal{C}_2}\gamma_\nu\gamma_\mu = (1-\gamma_\mu\Gamma_1)(1-\gamma_\nu\Gamma_2).
\end{equation}
When multiplying this by $\rho$, we obtain the products $(1+\gamma_\mu\Gamma_1)(1-\gamma_\mu \Gamma_1) = (1+\gamma_\nu\Gamma_2)(1-\gamma_\nu \Gamma_2) = 0$, and thus $F_{\mu,\nu}$ vanishes.

Lastly, let us introduce the conditional mutual information (CMI)~\cite{sang2025}, which is discussed later to pinpoint the position of the critical point. First, given a subsystem $A\subset \{1,\dots N\}$ of the physical chain, consider the von Neumann entropy $S(A) = -\Tr(\rho_A\log_2\rho_A)$, where $\rho_A$ is the reduced density matrix of the subsystem. Given three disjoint regions $A$, $B$, and $C$, the CMI is defined as
\begin{equation}\label{cmi}
    I(A:C|B) = S(A\cup B)+ S(B\cup C) - S(B) - S(A\cup B \cup C).
\end{equation}
This is a measure of the correlations between $A$ and $C$, given the knowledge of the state of $B$. The von Neumann entropy, and thus the CMI, can be evaluated explicitly from the cluster picture. Among the $K$ clusters of a state, let $\{\mathcal{C}_1,\dots, \mathcal{C}_{\Tilde{K}}\}$ be the $\Tilde{K}\leq |A|$ ones that are entirely contained in $A$, and let $\rho_{\mathcal{C}_k}$ be the corresponding contributions to Eq.~\eqref{cluster_state}. The reduced density matrix is then given by $\rho_A = \left(\prod_{k=1}^{\Tilde{K}} \rho_{\mathcal{C}_k}\right)/2^{|A|}$. This is a (generally mixed) stabilizer state, implying that its spectrum is flat: as a consequence, the von Neumann entropy equals the second Rényi entropy $S(A) = -\log_2\Tr\rho_A^2 = |A|-\Tilde{K}$. Applying this to Eq.~\eqref{cmi} when $A\cup B \cup C$ covers the full system, we obtain that the CMI counts the number of clusters that connect subsystems $A$ and $C$.

\section{Critical line and scaling collapse}
\begin{figure}[t!]
  \includegraphics[width=\textwidth]{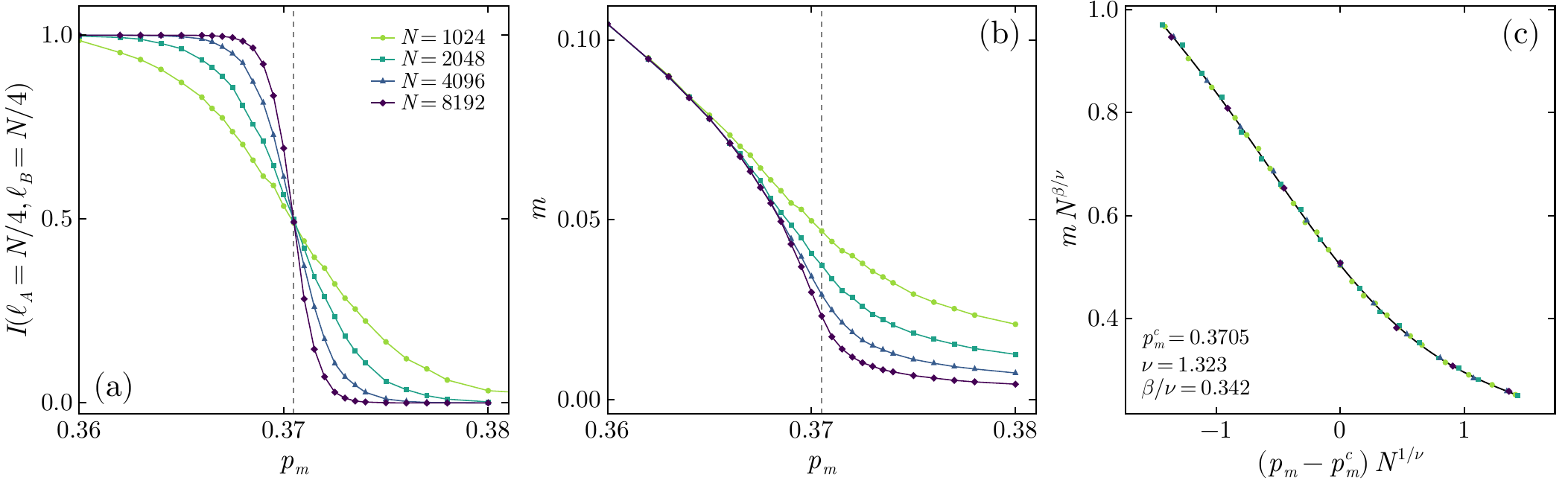}
  \caption{Analysis of the CMI and the density $m$ in the vicinity of the transition. (a) Crossing point of the CMI at different system sizes, locating the transition. (b) Decay of $m$ close to the critical point, showing the gradual formation of the $m\sim |p_m-p_m^c|^\beta$ scaling for $p_m<p_m^c$. (c) Scaling collapse of $m$, presented with the best-fit parameters. Data for $p_d=0.1$, averaged over $5000$ random realizations.}
  \label{f:scaling}
\end{figure}
We now illustrate how we locate the critical line $p_m^c(p_d)$ and extract the critical exponents from a scaling collapse analysis. The value of the critical point used in Fig.~\ref{f:phase_diagram}(b) is extracted from the CMI. First, let us assume that $A$ and $C$ are subsystems of $\ell_A=N/4$ qubits each lying at opposite sides of the periodic chain, so that $B$ is made by two disconnected segments of length $\ell_B=N/4$ each. Similarly to what we did for the correlators, we introduce an averaged CMI $I(\ell_A,\ell_B)$ by averaging $I(A:C|B)$ over the $N/2$ distinct translations of the tripartition along the ring, as well as over the ensemble of random realizations. As we show in Fig.~\ref{f:scaling}(a), curves corresponding to different system sizes exhibit a sharp crossing point, which pinpoints $p_m^c$. As mentioned above, the CMI measures the number of clusters that connect $A$ and $C$: this approaches one in the SWSSB phase due to the formation of a macroscopic cluster, whereas it is zero in the trivial phase. As a consequence, $I(\ell_A=N/4,\ell_B=N/4)$ behaves as a dimensionless order parameter obeying a scaling relation of type $g((p_m-p_m^c(p_d))N^{1/\nu})$, without featuring any exponent $\beta$.

The critical exponents $\nu$ and $\beta$ presented in Fig.~\ref{f:percolation}(b, c) are obtained jointly from the density $m$, shown in Fig.~\ref{f:scaling}(b). For each value of $p_d$ considered, we assume the scaling form of Eq.~\eqref{scaling} and find the optimal fit treating $p_m^c$, $\nu$, and $\beta/\nu$ as free parameters. The critical point $p_m^c$ could also be extracted in advance from the CMI, but we choose to let it free to avoid introducing any bias. We consider the same system sizes presented in Fig.~\ref{f:scaling}(a). An example of the scaling collapse for $p_d=0.1$ is presented in Fig.~\ref{f:scaling}(c). The error bars of the critical exponents are estimated by combining a bootstrap over realizations with the spread of results under variations of the fit settings (range of system sizes, window of $p_m$ values, fitting degrees of freedom). As a robustness test, we further checked that the values of $p_m^c$ and $\nu$ obtained from $m$ and from $I(\ell_A,\ell_B)$ are compatible.

\end{document}